%% file: Indam_GLPNST.tex
\pdfoutput=1
\documentclass{svproc}
\usepackage{amsmath, amsfonts, amssymb}
\usepackage{mathrsfs}
\usepackage{epic,eepic}  %
\usepackage{graphics,graphicx}
\usepackage{epsfig}
\usepackage{epstopdf}
\usepackage{tikz}        %
\usepackage{xcolor}      %
\usepackage{color}
\usepackage{float}
\usepackage{enumitem}
\usepackage{url}
\definecolor{paleGray}{HTML}{F2F2F2}
\definecolor{moderateGray}{HTML}{E6E6E6}

\definecolor{azure}{HTML}{42BDCD}		%
\definecolor{slateBlue}{HTML}{5B85B9}	%
\definecolor{richPlaster}{HTML}{F2D7C7}	%
\definecolor{muteCoral}{HTML}{F79B71}	%
\definecolor{lightGold}{HTML}{F6DE7F}	%

\definecolor{limeGreen}{HTML}{76B947}   %
\definecolor{pinkyRed}{HTML}{FD0A94}    %
\definecolor{berryRed}{HTML}{F20550}	%

\newcommand {\bydef}{\,\raise.07485ex\hbox{:}\kern-.025em\hbox{=}\,}

\newcommand{\Skw}{{\mathbb{S}\textrm{kw}}}

\newcommand {\Bc}  {\mathcal{B}}

\newcommand {\Dc}  {\mathcal{D}}
\newcommand {\Ec}  {\mathcal{E}}
\newcommand {\Fc}  {\mathcal{F}}

\newcommand {\Kc}  {\mathcal{K}}
\newcommand {\Ic}  {\mathcal{I}}

\newcommand {\Wc}  {\mathcal{W}}

\newcommand {\bb} {\mathbf{b}}

\newcommand {\eb} {\mathbf{e}}

\newcommand {\gb} {\mathbf{g}}

\newcommand {\ib} {\mathbf{i}}

\newcommand {\lb} {\mathbf{l}}

\newcommand {\tb} {\mathbf{t}}
\newcommand {\ub} {\mathbf{u}}
\newcommand {\vb} {\mathbf{v}}

\newcommand {\wb} {\mathbf{w}}

\newcommand {\Ab} {\mathbf{A}}
\newcommand {\Bb} {\mathbf{B}}
\newcommand {\Cb} {\mathbf{C}}

\newcommand {\Fb} {\mathbf{F}}
\newcommand {\Gb} {\mathbf{G}}

\newcommand {\Kb} {\mathbf{K}}

\newcommand {\Lb} {\mathbf{L}}

\newcommand {\Qb} {\mathbf{Q}}

\newcommand {\Sb} {\mathbf{S}}
\newcommand {\Tb} {\mathbf{T}}
\newcommand {\Ub} {\mathbf{U}}
\newcommand {\Vb} {\mathbf{V}}
\newcommand {\Xb} {\mathbf{X}}

\newcommand {\Wb} {\mathbf{W}}

\newcommand {\Go} {\mathbb{G}}
\newcommand {\Ho} {\mathbb{H}}

\newcommand {\Po} {\mathbb{P}}

\newcommand{\Sigmab}{\boldsymbol\Sigma}

\newcommand{\cdota}{\boldsymbol{\cdot}}

\newcommand{\GL}[1]{\textcolor{black}{#1}}

\newcommand{\dd} {\textrm{d}}

\input{packages.tex}

\begin{document}
\mainmatter              %
\title{Bridging material and spatial formulations of flow rules for growth and remodeling}
\titlerunning{Bridging material and spatial flow rules for remodeling}  %
\author{Giulio Lucci\inst{1} \and Paola Nardinocchi\inst{1}
 \and Stefano Turzi\inst{2}}
\authorrunning{G. Lucci et al.} %
\tocauthor{Giulio Lucci, Paola Nardinocchi, Stefano Turzi}
\institute{Sapienza Universit\` a di Roma, Rome 00185, Italy\\
\email{giulio.lucci@uniroma1.it, paola.nardinocchi@uniroma1.it},
\and
Politecnico di Milano, Milano 20133, Italy\\
\email{stefano.turzi@polimi.it}}

\maketitle              %

\begin{abstract}
Modeling inelastic processes in active materials and biological tissues constitutes a central challenge within continuum mechanics. These macroscopic behaviors are often governed by physical processes occurring at a microstructural level, distinct from the bulk scale of standard continuum mechanics. Consequently, the accurate description of such materials necessitates a recognition of their inherent hierarchical structure and demands a suitable modeling approach.
At the continuum scale, the cumulative effect of these microstructural changes  manifests as an evolution of an intrinsic material property, namely, a metric. This evolution can be tracked through a flow rule, which is mathematically coupled to the standard equations of mechanics via an Eshelby-like term.
The current study reviews and critically examines the flow rules typically employed to describe the evolution of the intrinsic metric, with particular focus on establishing theoretical relations between the material (Lagrangian)  and spatial (Eulerian) formulations. Several noteworthy relationships among different measures of metric rate are demonstrated. Finally, the conditions under which material and spatial representations of the same inelastic processes are equivalent are discussed, employing appropriate pull-back and push-forward operators.
\end{abstract}
\section{Introduction}
Active materials and biological tissues undergo continuous changes in the internal structure that affect their macroscopic mechanical response. Capturing these phenomena within a continuum mechanical framework requires moving beyond classical elasticity to account for inelastic processes that alter the remodeled state of the material. A powerful strategy is to describe such changes through the evolution of a metric tensor, which encodes the effect of inelastic processes on the local geometry of the material. The governing equations for this metric evolution, commonly termed \emph{flow rules}, must be formulated consistently with the principles of thermodynamics and, ideally, should admit equivalent representations in both material (Lagrangian) and spatial (Eulerian) settings. The present work addresses precisely this issue, examining the conditions under which flow rules written in terms of different metric measures describe the same underlying evolution.\\
The establishment of the flow rules which govern the evolution of the remodeling fields  can be carried out  following the approach proposed in \cite{DiCarlo:2002}. First, the state variables which describe continuum remodeling are introduced together with their time rates of change (velocities), and multiple equivalent choices are possible.
Second, the elementary internal $\dd \Wc^i$ and external $\dd \Wc^e$ virtual powers expended by internal and external forces on  virtual velocities are written and used to introduce the stress measures and the internal remodeling actions, on the one side, and the bulk and contact forces together with the external remodeling sources, on the other side. Third, an energy imbalance is imposed: it requires that the disparity between the stress power, that is, the internal power $\dd \Wc^i$ expended on actual velocities, and the time rate of the elementary elastic energy $\dd\Fc$ be non-negative for any admissible choice of actual velocities. This disparity defines the power dissipated in the remodeling process.
The constitutive equations for stress and internal remodeling actions are then selected in accordance with the energy imbalance, following the procedure outlined in \cite{Coleman:1963}.
Finally, the flow rules are established. It is convenient to write them in the form of an evolution equation for a characteristic metric of the continuum, which is altered by the remodeling processes \cite{Ciambella:2024}. \\
An alternative, yet equivalent, derivation of the balance equations and the remodeling flow rule can be obtained by imposing the integral free energy imbalance for any isothermal mechanical process and for any part of the body \cite{Gurtin:2010}. A key assumption in this framework is that energy dissipation occurs exclusively through a remodeling process \cite{Turzi:2016,Turzi:2017,Turzi:2023}. Under this assumption, the balance equations associated with non-dissipative processes can be derived, allowing for the identification of the conservative components of the Cauchy stress tensor and of the molecular fields. The remaining terms in the dissipation functional are then associated with irreversible processes and govern material remodeling. In accordance with the principles of irreversible thermodynamics, the remodeling flow rule is finally prescribed so as to ensure the non-negativity of the dissipation. \\
The key issue we intend to address here is that different metrics can be used to describe the remodeling processes,  and our central aim is to identify the conditions on the elastic energy and the dissipated power that must be satisfied for flow rules based on different metrics to be equivalent. \\
The paper begins with a discussion of the relationships between the different metrics that emerge in mechanics when remodeling processes are considered, and between the corresponding time rates. Subsequently, spatial and material flow rules are derived,  and the conditions under which they become equivalent, in a sense that will be made precise, are established and discussed.
\section{Metrics and metric rates}
Within the framework for mechanics of growth and remodeling (which we treat as synonymous hereafter) \cite{DiCarlo:2002,Goriely:2017,Nardinocchi:2013}, the remodeling process in a continuous body is described by introducing the multiplicative decomposition of the deformation gradient into an elastic and an inelastic component, where the latter is intended to locally measure the remodeled state. The decomposition introduces a well-known indeterminacy in the description of the intermediate remodeled state of the body \cite{Lubarda:2004,GreenNaghdi:1971}. To overcome this issue, the notion of an \emph{intrinsic metric} is introduced \cite{Sharon:2004,Efrati:2009,Teresi:2022}, distinguishing it from both the current and the reference metric. The intrinsic metric has some important characteristics: (i) it may evolve in time even when the body is not deforming, i.e., the current metric remains constant; (ii) it differs from the reference metric, which corresponds to a fixed and specific state of the body; and (iii) it can be used to describe the time-dependent evolution of the remodeling processes.\\
However, the choice of an intrinsic metric to describe remodeling is not unique, and is often dictated by different viewpoints in continuum mechanics. In the following, we highlight the differences and relationships among various alternatives.

\subsection{Reference and current metrics}
We start by recalling some standard concepts in continuum mechanics to introduce our notation, which is mainly borrowed from \cite{Gurtin:2010}. We denote by $\Bc$ and $\Bc_t$ the reference and current configuration of a continuum body, respectively. Both of them are assumed to occupy a regular region of the Euclidean ambient space $\Ec$ and the motion $f:\Bc\times\Ic\to\Ec$ maps a material point $y\in\Bc$ to the position $x\in\Bc_t$ it occupies at time $t\in\Ic\subset\mathbb{R}$. The deformation gradient $\Fb=\nabla f$ maps a reference line element $\mathbf{\dd y}$ at $y$ to a line element $\mathbf{\dd x}=\Fb\mathbf{\dd y}$ at $x$. The corresponding velocity field $\vb(x,t)$ is such that $\vb(f(y,t),t) = \dot\ub(y,t)$ with $\ub(y,t) = f(y,t)-y$ being the displacement field of the body and a superposed dot denoting the time derivative.\\
Whereas $\Ec$ is equipped with the standard \textit{Euclidean metric} based on the Cartesian reference system $(\ib_1,\ib_2,\ib_3)$,  typically the \textit{reference metric} $\eb$  is adapted to the reference region $\Bc$ and the  \textit{current metric} $\gb$  is related to the deformation.
More precisely, given $y\in\Bc$ and a system of curvilinear coordinates $(\Gamma^1,\Gamma^2,\Gamma^3)$ such that $y=\phi(\Gamma^1,\Gamma^2,\Gamma^3)$, we denote by $\eb_i=\partial y/\partial\Gamma^i$ ($i=1,2,3$) the vectors of the material covariant basis\footnote{For example, the cylindrical metric is based on the coordinates $(\Gamma^1,\Gamma^2,\Gamma^3)=(r,\theta,z)$ and we write  $y=o+r\,\eb_1(\theta) + z\,\eb_3$ with $\eb_3=\ib_3$ and $\eb_1(\theta)=\cos\theta\ib_1 + \sin\theta\ib_2$. It follows that  $\eb_2=r\eb_1'$.}, introduce the contravariant (or dual) material basis $\eb^i$ such that  $\eb_i\cdot\eb^j=\delta_{ij}$, and write the metric tensor $\eb:=e_{ij} \,\eb^i\otimes\eb^j$ with covariant components $e_{ij} = \eb_i\cdot\eb_j$.
Likewise, it is possible to introduce a second system of curvilinear coordinates $(\gamma^1,\gamma^2,\gamma^3)$ to locally parametrize the current configuration such that $x=\hat{\phi}(\gamma^1,\gamma^2,\gamma^3)$. The deformation is then described in terms of the functions $\gamma^h = \gamma^h (\Gamma^k)$. We denote by $\hat{\eb}_i=\partial x/\partial\gamma^i$ ($i=1,2,3$) the covariant coordinate basis, tangent to the spatial coordinate lines, and introduce the corresponding contravariant basis $\hat{\eb}^i$. In such a case, the deformation gradient is written as:
\begin{equation}
\Fb = \frac{\partial \gamma^h}{\partial\Gamma^k} \, \hat{\eb}_h \otimes \eb^k \, .
\end{equation}
For simplicity, throughout this work we identify tangent and cotangent spaces by exploiting the Euclidean structure of the reference and current configurations, via the musical isomorphism induced by the Euclidean metric. As a consequence, vectors and 1-forms are treated interchangeably, their distinction being purely notational and related to the chosen coordinate basis. The same convention applies to endomorphisms and bilinear forms, that is, to mixed, covariant, and contravariant tensors, which are likewise identified through the Euclidean metric.

A standard simplification in this context is to use the \emph{convected coordinates}, i.e., to use a single material coordinate system $(\Gamma^1,\Gamma^2,\Gamma^3)$ to parametrize the positions of the material $y$ and spatial $x$ points. By doing so, we are
effectively taking the coordinates to convect with the deformation of the body, and the spatial coordinate lines are described by $x= f(y)=(f\circ\phi)(\Gamma^1,\Gamma^2,\Gamma^3)$, when varying one $\Gamma^i$ at a time. Hence, the spatial covariant basis vectors, tangent to the convected coordinate lines, are defined by $\gb_{i}=\partial x/\partial\Gamma^i = \partial (f\circ\phi)/\partial\Gamma^i$ ($i=1,2,3$). The deformation gradient is then written as $\Fb = \gb_{k} \otimes \eb^k$, so that $\gb_{k} = \Fb\eb_k$. The contravariant spatial basis is such that  $\gb_i\cdot\gb^j=\delta_{ij}$ and we introduce the current metric tensor $\gb = g_{ij} \, \gb^{i}\otimes\gb^{j}$, with covariant components $g_{ij} = \gb_i \cdot \gb_j$. Finally, we have $\Fb^{\rm T} = \eb^j\otimes\gb_j$, $\Fb^{-1} = \eb_j\otimes\gb^j$, $\Fb^{\rm -T}=\gb^j \otimes\eb_j$, $\gb^i =\Fb^{\rm -T}\eb^i$, $\Fb\Fb^{-1}=\gb$ and  $\Fb^{-1}\Fb=\eb$.\\
Given a material vector $\vb = v^i \eb_i$, its push-forward under the deformation $f$ is defined as
\begin{equation}
f_{*}(\vb) = v^i f_{*}(\eb_i) = v^i \gb_i = \Fb \vb \, ,
\end{equation}
an operation that we refer to as the \emph{contravariant push-forward}. Likewise, the push-forward of a material 1-form $\wb = w_i \eb^i$ is given by
\begin{equation}
f_{*}(\wb) = w_i f_{*}(\eb^i) = w_i \gb^i = \Fb^{\rm -T} \wb \, ,
\end{equation}
which we denote as the \emph{covariant push-forward}. It follows that the contravariant push-forward (and, correspondingly, the contravariant pull-back) preserves contravariant components, whereas the covariant push-forward (and the covariant pull-back) preserves covariant components.

The same reasoning extends naturally to second-rank tensors, with the specific form of the push-forward or pull-back depending on whether the tensor is regarded as contravariant, covariant, or mixed. Specifically, we write the right $\Cb$ and left $\Bb$ Cauchy-Green tensors and note that $\Cb=\Fb^{\rm T}\Fb$ is the \textit{covariant pull-back} of $\gb$ while $\Bb=\Fb\Fb^{\rm T}$ is the \textit{contravariant push-forward} of $\eb$, that is, introducing the covariant and contravariant pull-back operators $\Po$ and $\bar\Po$ \cite{Gurtin:2010}, we write
\begin{align}
\Cb&=\Fb^{\rm T}\Fb = (\eb^h \otimes \gb_h)(\gb_k \otimes \eb^k) = g_{hk} \, \eb^h \otimes \eb^k
= \Fb^{\rm T}(g_{hk}\gb^h \otimes \gb^k)\Fb = \Po[\gb] \, , \\[3mm]
\Bb&=\Fb\Fb^{\rm T} = (\gb_k \otimes \eb^k) (\eb^h \otimes \gb_h) = e^{kh} \, \gb_k \otimes \gb_h
= \Fb (e^{kh} \eb_k \otimes \eb_h) \Fb^{\rm T} = \bar\Po^{-1}[\eb],
\end{align}
from which we derive $\Cb\cdot\eb_{i}\otimes\eb_{j}=g_{ij}$ and $\Bb\cdot\gb^{i}\otimes\gb^{j}=e^{ij}$.
Likewise, it is possible to show that $\Cb^{-1}=\Fb^{-1}\Fb^{\rm -T}$ is the contravariant pull-back of $\gb$ and $\Bb^{-1}=\Fb^{\rm -T}\Fb^{-1}$ is the covariant push-forward of $\eb$:
\begin{eqnarray}
\Cb^{-1}&=&g^{ij} \,\eb_i \otimes \eb_j = \bar\Po[\gb]\quad\Rightarrow\quad\Cb^{-1}\cdot\eb^{i}\otimes\eb^{j}=g^{ij}\,,\\[3mm]
\Bb^{-1}&=&e_{ij} \,\gb^i \otimes \gb^j = \Po^{-1}[\eb] \quad\Rightarrow\quad\Bb^{-1}\cdot\gb_{i}\otimes\gb_{j}=e_{ij}\,.
\end{eqnarray}

Both $\Cb$ and $\Bb$ change with the deformation and, in continuum mechanics, both can be used to describe the strains experienced by the body. Their inverses $\Cb^{-1}$ and $\Bb^{-1}$ are less commonly used, even though they are equally legitimate. For later reference, it is worth noting that under a change in observer we write $\Fb^\star=\Qb\Fb$, with $\Qb$ a rotation, and find that  $\Cb$ and $\Cb^{-1}$ are invariant whereas $\Bb$ and $\Bb^{-1}$ are frame-indifferent\footnote{We adopt a slight abuse of notation by not distinguishing between material and spatial representations of tensor fields. To be precise, one should write $\Bb_m=\Fb\eb\Fb^{\rm T}$ with $\Bb_m$ the material representation of the spatial strain tensor $\Bb$, or $\Bb=(\Fb\eb\Fb^{\rm T})_s$ with $(\Fb\eb\Fb^{\rm T})_s$ the spatial representation of the material tensor $\Fb\eb\Fb^{\rm T}$.}.\\
Pull-back and push-forward operators are based on the mapping properties of the deformation gradient and its inverse, transpose, and inverse-transpose. It is evident that, if $\Cb$ is the \textit{covariant pull-back} of $\gb$, then $\gb$ is the \textit{covariant push-forward} of $\Cb$ and we write $\gb=\Po^{-1}[\Cb]$. Likewise, if $\Bb$ is the \textit{contravariant push-forward} of $\eb$, it is also true that $\eb$ is the \textit{contravariant pull-back} of $\Bb$ and we write $\eb=\bar\Po[\Bb]$. We also recall that the operators $\Po$ and $\bar\Po$ are denoted as covariant and contravariant, respectively, as they preserve the covariant or contravariant components of the tensors they relate.
\subsection{Intrinsic metrics}
\label{im}
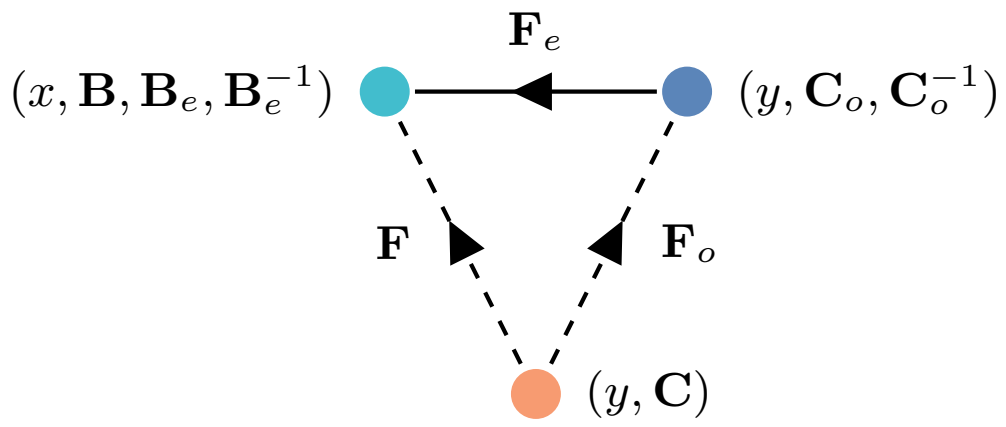
\begin{figure}[H]
\centering
\begin{tikzpicture}[scale=1]%
\def\xs{2}; %
\def\ys{15};
\def\xd{2}; %
\def\yd{10};
\def\xo{2}; %
\def\yo{5};
\def\xg{2}; %
\def\yg{0};
\filldraw[muteCoral] (\xs,\ys) circle (4.5pt) node[black,right=6pt] {$(y,\Cb)$};
\filldraw[slateBlue] (\xs+1,\ys+2) circle (4.5pt)
node[black,right=1.3cm,above=6pt] {$ $};
\filldraw[] (\xs+1,\ys+2) node[right=6pt] {$(y,\Cb_o,\Cb_o^{-1})$};
\filldraw[azure] (\xs-1,\ys+2) circle (4.5pt) node[black,above=6pt] {$ $};
\filldraw[] (\xs-1,\ys+2)  node[left=6pt] {$(x,\Bb,\Bb_e,\Bb_e^{-1})$};
\draw[thick, dashed]    (\xs+0.1,\ys+0.2) -- (\xs+1-0.1,\ys+2-0.2)
node[solid,currarrow,pos=0.5,xscale=1,sloped,scale=1.5]{};
\draw (\xs+0.5,\ys+1) node[right=6pt]{$\Fb_o$};
\draw[thick, dashed]    (\xs-0.1,\ys+0.2) -- (\xs-1+0.1,\ys+2-0.2)
node[solid,currarrow,pos=0.5,xscale=-1,sloped,scale=1.5]{};
\draw (\xs-0.5,\ys+1) node[left=6pt]{$\Fb$};
\draw[thick]    (\xs+1-0.2,\ys+2) -- (\xs-1+0.2,\ys+2)
node[currarrow,pos=0.5,xscale=-1,sloped,scale=1.5]{};
\draw (\xs,\ys+2.4) node[]{$\Fb_e$};
\end{tikzpicture}
\caption{The \emph{three states triangle} scheme exploits the role of the multiplicative decomposition of the deformation gradient and highlights the difference between the spatial and material current metrics  $\Bb$ and $\Cb$ and between the spatial and material intrinsic metrics $(\Bb_e, \Bb_e^{-1})$ and $(\Cb_o, \Cb_o^{-1})$.}
\label{Fig:triangle_01}
\end{figure}

The multiplicative decomposition $\Fb=\Fb_e\Fb_o$ of $\Fb$ into an elastic component $\Fb_e$ and an inelastic component $\Fb_o$ (see the sketch in Figure~\ref{Fig:triangle_01}) allows one to locally measure the remodeled state. For example, given a line element $\mathbf{\dd y}$ at $y\in\Bc$, $\Fb_o\mathbf{\dd y}$ is the remodeled line element at $y\in\Bc$ which may be different from $\mathbf{\dd x}=\Fb\mathbf{\dd y}$ at $x\in\Bc_t$. As mentioned above, the indeterminacy of the remodeled state introduced by the decomposition can be overcome by introducing suitable intrinsic metrics and using them to describe the remodeling process.
We define
\begin{equation}\label{metr0}
\Cb_o:=\Fb_o^{\rm T}\Fb_o\quad\textrm{and}\quad \Bb_e^{-1}:=\Fb_e^{\rm -T}\Fb_e^{-1} \,.
\end{equation}
These tensors and their inverses $\Cb_o^{-1}$ and $\Bb_e$ are the  metrics that can be used to describe the remodeled state. Note that $\Cb_o$ is the covariant pull-back of $\Bb_e^{-1}$, while its inverse $\Cb_o^{-1}$ is the  contravariant pull-back of $\Bb_e$:
\begin{eqnarray}   \Cb_o&=&\Fb^{\rm T}\Bb_e^{-1}\Fb=\Po[\Bb_e^{-1}]\,,\nonumber\\[3mm]
\Cb_o^{-1}&=&\Fb^{-1}\Bb_e\Fb^{\rm -T} = \bar\Po[\Bb_e]\,.\label{metr1}
\end{eqnarray}
Equivalently, $\Bb_e$ is the contravariant push-forward of $\Cb_o^{-1}$, and $\Bb_e^{-1}$ is the covariant push-forward of $\Cb_o$:
\begin{equation}\label{metr2}
\Bb_e= \bar\Po^{-1}[\Cb_o^{-1}]\quad\textrm{and}\quad
 \Bb_e^{-1} = \Po^{-1}[\Cb_o]\,.
\end{equation}
\begin{table}
\centering\renewcommand{\arraystretch}{1.5}
\begin{tabular}{|l|c|c|}
\hline
\cellcolor{moderateGray}  & \cellcolor{moderateGray} material metric  &  \cellcolor{moderateGray}  spatial metric \\
\hline
\cellcolor{moderateGray} contravariant & \cellcolor{white} $\Cb_o^{-1}$& $\Bb_e$\\
\hline
\cellcolor{moderateGray} covariant  &   $\Cb_o$ &   $\Bb_e^{-1}$\\
\hline
\end{tabular}
\medskip
\caption{\label{tabTit} Relations between material and spatial intrinsic metrics.}
\end{table}

We focus on one  specific choice and use $\Cb_o^{-1}$ and $\Bb_e$, or their inverses, as material and spatial descriptors of a remodeling process leaving the analysis of different choices to future studies.
It is worth noting that, given a material line $\lb$ at $y\in\Bc$ and its remodeled and current counterparts $\Fb_o\lb$ and $\Fb\lb$,  the stretches under $\Fb_o$ and under $\Fb$ are
\begin{equation}
    \lambda(\lb)=\frac{\vert\Fb\lb\vert}{\vert\lb\vert}=(\Cb\lb\cdot\lb)^{1/2}\quad\textrm{and}\quad
 \lambda_o(\lb)=\frac{\vert\Fb_o\lb\vert}{\vert\lb\vert} =(\Cb_o\lb\cdot\lb)^{1/2}\,.
\end{equation}
Thus, the stretch experienced by the same material line from its remodeled state $\Fb_o\lb$ to its visible state $\Fb\lb$, commonly identified with the \textit{elastic stretch}, is
\begin{equation}
    \lambda_e(\lb)=\frac{\vert\Fb\lb\vert}{\vert\Fb_o\lb\vert} =\frac{(\Cb\lb\cdot\lb)^{1/2}}{(\Cb_o\lb\cdot\lb)^{1/2}}=\frac{\lambda(\lb)}{\lambda_o(\lb)}\,,
\end{equation}
that is, it is known once $\lambda(\lb)$ and $\lambda_o(\lb)$ are known. Generalizing, the intrinsic metric $\Cb_o$ and the right Cauchy-Green tensor $\Cb$ determine the elastic stretch of the body.
\subsection{Metric rates}
In the previous section, it has been shown that the intrinsic metrics defined by $\Cb_o$, $\Bb_e^{-1}$ and their inverses are related through the covariant and contravariant pull-back/push-forward operators by Eqs.~\eqref{metr1}--\eqref{metr2}. The corresponding rates are also related, as we show below.\\
From Eq.~\eqref{metr1}, we find
\begin{eqnarray}
\dot\Bb_e &=& \Fb(\Cb_o^{-1})^{\cdota}\,\Fb^{\rm T} + \Lb\Bb_e+\Bb_e\Lb^{\rm T}\,,\nonumber\\[3mm]
(\Bb_e^{-1})^{\cdota} &=& \Fb^{\rm-T}\dot\Cb_o\Fb^{-1} - \Lb^{\rm T}\Bb_e^{-1} -\Bb_e^{-1}\Lb\,,
\end{eqnarray}
where $\Lb:=\nabla\vb=\dot\Fb\Fb^{-1}$ is the velocity gradient. These two rates suggest the introduction of the co-deformational derivatives of a spatial tensor $\Ab$, namely the \emph{upper-convected derivative} $\Ab^\triangledown$ and the \emph{lower-convected derivative} $\Ab^\vartriangle$. Specifically, we find:
\begin{eqnarray}
\Bb_e^\triangledown &:=& \dot\Bb_e - \Lb\Bb_e -\Bb_e\Lb^{\rm T}=\Fb(\Cb_o^{-1})^{\cdota} \,\Fb^{\rm T}= \bar\Po^{-1}\left[(\Cb_o^{-1})^{\cdota}\right]\,,\label{rates}\\[3mm]
(\Bb_e^{-1})^\vartriangle &:=& (\Bb_e^{-1})^{\cdota} + \Lb^{\rm T}\Bb_e^{-1} +\Bb_e^{-1}\Lb = \Fb^{\rm -T}\dot\Cb_o\Fb^{-1}= \Po^{-1}\bigl[\dot\Cb_o\bigr]\,.\nonumber
\end{eqnarray}
Thus, $\Bb_e^\triangledown$ and $(\Bb_e^{-1})^\vartriangle$ are the contravariant and covariant push-forwards of $(\Cb_o^{-1})^{\cdota}$ and $\dot\Cb_o$, respectively. When the intrinsic metric of the remodeled state does not evolve, $\dot\Cb_o$ and $(\Cb_o^{-1})^{\cdota}$ vanish, and so do $\Bb_e^\triangledown$ and $(\Bb_e^{-1})^\vartriangle$.\\
\begin{table}
\centering\renewcommand{\arraystretch}{1.5}
\begin{tabular}{|l|c|c|}
\hline
\cellcolor{moderateGray}  & \cellcolor{moderateGray} material metric  &  \cellcolor{moderateGray}  spatial metric \\
\hline
\cellcolor{moderateGray} contravariant & \cellcolor{white} $(\Cb_o^{-1})^{\cdota}$& $\Bb_e^\triangledown$\\
\hline
\cellcolor{moderateGray} covariant  &   $\dot\Cb_o$ &   $(\Bb_e^{-1})^\vartriangle$\\
\hline
\end{tabular}
\medskip
\caption{\label{tabTit2} Relations between material and spatial  intrinsic metric rates.}
\end{table}

\section{Balance equation and flow rules}
In this section, we derive the flow rules governing the evolution of the remodeled state, based on the intrinsic metrics introduced previously. We focus on aspects specific to remodeling, namely, the associated dissipation inequality and constitutive assumptions, while standard continuum mechanics concepts, such as the balance of linear momentum, are taken as given. We separately examine a spatial and a material approach, aiming to bridge them via appropriate conditions.
\subsection{The spatial approach}
Following the spatial approach, we may use the elastic strain field $\Bb_e$ (or $\Bb_e^{-1}$) to describe the intrinsic metric that characterizes the remodeled state. The corresponding velocities are  $(\vb,\Bb_e^{\triangledown})$ and $(\vb,(\Bb_e^{-1})^{\vartriangle})$, respectively. We choose here to describe the evolution of the intrinsic metric through $\Bb_e^{\triangledown}$ and write the powers expended by the external and internal forces as
\begin{equation}\label{WeWi}
    \dd\Wc_e=(\bb_s\cdot\vb + \varrho\Sigmab\cdot\Bb_e^{\triangledown})\,\dd v+\tb_s\cdot\vb\,\dd a\quad\textrm{and}\quad
\dd\Wc_i=(\Tb\cdot\nabla\vb + \GL{\varrho}\Gb\cdot\Bb_e^{\triangledown})\,\dd v\,,
\end{equation}
where $\bb_s$ and $\tb_s$ are the external body and contact forces, $\varrho\Sigmab$ is the external activity source, $\Tb$ is the Cauchy stress, and $\GL{\varrho}\Gb$ is the inner remodeling force. The principle of virtual powers delivers the balance equations of the model; in particular, the balance of remodeling forces writes as $\varrho\Gb = \varrho\Sigmab$.

We introduce the elementary elastic energy $\dd\Fc$ defined in terms of the specific free energy density $\psi_s$ as
\begin{equation}\label{psis}
    \dd\Fc=\varrho \,\psi_s \,\dd v \quad\textrm{with}\quad
\psi_s(x,t)=\hat\psi_s(\Bb(x,t),\Bb_e(x,t))\,,
\end{equation}
and $\varrho$ the current mass density. Then, we prescribe the energy imbalance. Neglecting the elementary kinetic energy $\dd\Kc$, this reads
\begin{equation}\label{enim}
 \dd\Dc=\dd\Wc_e-(\dd\Kc)^{\cdota}-(\dd\Fc)^{\cdota} \simeq \dd\Wc_i  -(\dd\Fc)^{\cdota}\geq 0\,,
\end{equation}
where $\Dc$ is the dissipation density.
The requirement of frame-indifference for $\dd\Wc_i$ \cite{Gurtin:2010} yields the frame-indifference of $\Tb$ and $\Gb$ and the symmetry of the Cauchy stress\footnote{It can be readily verified by observing that, under a change of frame, $(\Bb_e^*)^{\triangledown} = \Qb \Bb_e^\triangledown \Qb^{\rm T}$ and $\nabla\vb^\star=\Qb\nabla\vb\Qb^T + \dot\Qb\Qb^T$.}.
The remaining steps required to arrive at the flow rule for $\Bb_e$ are well documented in the literature (see, for instance, \cite{Ciambella:2024,Turzi:2017}). Here, we only note that
\begin{equation}\label{psisD}
 \dot\psi_s
 =\frac{\partial\hat\psi_s}{\partial\Bb}\cdot\dot\Bb + \frac{\partial\hat\psi_s}{\partial\Bb_e}\cdot\dot\Bb_e = 2\left(\frac{\partial\hat\psi_s}{\partial\Bb}\Bb + \frac{\partial\hat\psi_s}{\partial\Bb_e}\Bb_e\right)\cdot\nabla\vb +  \frac{\partial\hat\psi_s}{\partial\Bb_e}\cdot\Bb_e^{\triangledown}\,.
\end{equation}
Moreover, under the requirement that $\psi_s$ be frame-indifferent, i.e., \begin{equation}
\psi_s(\Bb,\Bb_e) = \psi_s(\Qb\Bb\Qb^{\rm T}, \Qb\Bb_e\Qb^{\rm T}) \qquad \forall \Qb\in\operatorname{SO}(3) \, ,
\end{equation}
it is possible to show that the term multiplying $\nabla\vb$ in Eq.~\eqref{psisD} is symmetric\footnote{This can be seen by considering the curve $\Qb(t) = \exp(t\Wb)$ in the rotation group $\operatorname{SO}(3)$, with $\Wb \in \Skw$, so that $\dot\Qb = \Wb\Qb$. Evaluating the frame-indifference condition along this curve and differentiating it with respect to $t$ at $t=0$ yields
\begin{equation*}
\frac{\partial \hat\psi_s}{\partial\Bb}\Bb - \Bb\frac{\partial\hat\psi_s}{\partial\Bb} + \frac{\partial \hat\psi_s}{\partial\Bb_e}\Bb_e - \Bb_e\frac{\partial\hat\psi_s}{\partial\Bb_e} = \mathbf{0} \, ,
\end{equation*}
which implies the stated symmetry.}.
Thus, we assume the following constitutive expressions:
\begin{equation}\label{cst1}
 \Tb =  2\varrho \,\left(\frac{\partial\hat\psi_s}{\partial\Bb}\Bb + \frac{\partial\hat\psi_s}{\partial\Bb_e}\Bb_e\right)\quad\textrm{and}\quad
 \Gb = \frac{\partial\hat\psi_s}{\partial\Bb_e} + \Gb^+\,,
\end{equation}
where we have separated the dissipation-less and the dissipative part $\Gb^+$  of the internal remodeling force. Now, Eq.~\eqref{enim} reads
\begin{equation}\label{dissI}
\Gb^+\cdot\Bb_e^{\triangledown}\geq 0\,,
\end{equation}
and we assume a linear dependence  of $\Gb^+$  on $\Bb_e^\triangledown$, to satisfy the energy imbalance along all processes, and introduce the \textit{spatial mobility tensor} $\Go$, a positive-definite fourth-order tensor such that
\begin{equation}\label{g+}
\Gb^+=\Go[\Bb_e^\triangledown]\quad\textrm{and}\quad
\Go[\Bb_e^\triangledown]\cdot\Bb_e^\triangledown\geq 0\,.
\end{equation}
Using  equations \eqref{cst1}$_2$ -- \eqref{g+}$_1$ in the balance equation of remodeling forces, we obtain the spatial flow rule for the intrinsic metric $\Bb_e$ which takes the form
\begin{equation}\label{FRs}
   \Go[\Bb_e^\triangledown]=\Sigmab - \frac{\partial\hat\psi_s}{\partial\Bb_e}\,.
\end{equation}
Equation \eqref{FRs}, supplemented by appropriate initial conditions on $\Bb_e$, describes the evolution of the remodeled state via the intrinsic metric, given the external source $\Sigmab$ and the energy function $\hat\psi_s$. The quantity on the right-hand side of \eqref{FRs} is usually denoted as the \textit{effective remodeling source}, which is the difference between the possible external sources, identified by $\Sigmab$, and the elastic internal source, given by the \textit{Eshelby tensor} $\varrho\partial\hat\psi_s/\partial\Bb_e$.
\subsection{The material approach}
Following the material approach, we may use the intrinsic metric $\Cb_o$ or $\Cb_o^{-1}$, and the corresponding velocity pairs are  $(\dot\ub,\dot\Cb_o)$ and $(\dot\ub,(\Cb_o^{-1})^{\cdota})$, respectively. Since we want to draw a connection with the spatial approach discussed above in terms of $\Bb_e$, Equation \eqref{rates} suggests considering the pair $(\dot\ub,(\Cb_o^{-1})^{\cdota})$ and writing the powers expended by the external and internal forces as
\begin{equation}\label{Wos}
\dd\Wc_e=(\bb\cdot\dot\ub + \varrho_R\Xb_o\cdot(\Cb_o^{-1})^{\cdota})\,\dd V + \tb\cdot\dot\ub\,\dd A\quad\textrm{and}\quad
\dd\Wc_i=(\Sb\cdot\nabla\dot\ub  + \GL{\varrho_R}\Kb_o\cdot(\Cb_o^{-1})^{\cdota})\,\dd V\,,
\end{equation}
where $\bb$ and $\tb$ are external body and contact forces, $\Sb$ is the first Piola--Kirchhoff stress tensor, and $\varrho_R\Xb_o$ and $\GL{\varrho_R}\Kb_o$ denote external and internal actions driving remodeling, respectively.
The relationships between the pairs of external/internal forces $(\Sigmab,\Gb)$ and $(\Xb_o,\Kb_o)$ are easily found by requiring that the external and internal powers be equal when evaluated on rates related by Eq.~\eqref{rates}$_1$ and observing that $\dd v = J\dd V$, with $J=\det\Fb$, and $\varrho \dd v = \varrho_{R} \dd V$:
\begin{equation}\label{smrelations1}
\Xb_o=\Po[\Sigmab] \quad\textrm{and}\quad
\GL{\Kb_o=\Po[\Gb]}\,.
    \end{equation}
As done before, we skip the standard steps required to derive the evolution equation and simply note that: (i) in the present material approach, the elementary elastic energy is defined in terms of the specific free energy density $\psi$ as\footnote{Our previous remark about the definition of elastic stretch (see  Subsection \ref{im}) justifies the constitutive choice of a specific elastic energy depending on $\Cb$ and $\Cb_o$ instead of depending solely on $\Cb_e=\Fb_e^{\rm T}\Fb_e$, as in  \cite{Nardinocchi:2013,Efrati:2009}, just to cite a few.}
\begin{equation}\label{psim}
    \dd\Fc=\varrho_R \, \psi \, \dd V \quad\textrm{with}\quad
    \psi(X,t)=\check\psi(\Cb(X,t),\Cb_o^{-1}(X,t))\,,
\end{equation}
and $\varrho_R=\varrho\,J$ the reference mass density; (ii) the local form of the energy imbalance requires that
\begin{equation}
 \Sb\cdot\dot\Fb +\GL{\varrho_R}\Kb_o\cdot(\Cb_o^{-1})^{\cdota} -\varrho_R\dot\psi\geq 0\,;
 \label{eq:diss_2}
\end{equation}
(iii) we have:
\begin{equation}\label{psiD}
 \dot\psi=\frac{\partial\check\psi}{\partial\Cb}\cdot\dot\Cb + \frac{\partial\check\psi}{\partial\Cb_o^{-1}}\cdot(\Cb_o^{-1})^{\cdota}= 2\Fb\frac{\partial\check\psi}{\partial\Cb}\cdot\dot\Fb +\frac{\partial\check\psi}{\partial\Cb_o^{-1}}\cdot(\Cb_o^{-1})^{\cdota}\,.
\end{equation}
Thus, we take the Piola stress and the internal remodeling force as
\begin{equation}\label{cst}
\Sb =  2\varrho_R\Fb\frac{\partial\check\psi}{\partial\Cb} \quad\textrm{and}\quad
 \Kb_o = \frac{\partial\check\psi}{\partial\Cb_o^{-1}} +\Kb_o^+\,,
\end{equation}
where we have separated the dissipation-less and the dissipative part of  the internal remodeling force. Eq.~\eqref{eq:diss_2} now reads
\begin{equation}
\Kb_o^+\cdot(\Cb_o^{-1})^{\cdota}\geq 0\,.
\end{equation}
To ensure that the energy imbalance is satisfied for all processes, we assume that $\Kb_o^+$ depends linearly on $(\Cb_o^{-1})^{\cdota}$ and introduce the \textit{material mobility tensor} $\Ho$ such that
\begin{equation}
\Kb_o^+= \Ho[(\Cb_o^{-1})^{\cdota}]\,.
\end{equation}
With this, the material flow rule for the intrinsic metric $\Cb_o^{-1}$ reads\footnote{\GL{By using the material balance equation of remodeling forces $\varrho_R\Xb_o = \varrho_R\Kb_o$ determined by the principle of virtual powers}.}

\begin{equation}\label{FRm}
    \Ho[(\Cb_o^{-1})^{\cdota}]=\Xb_o - \frac{\partial\check\psi}{\partial\Cb_o^{-1}}\,.
\end{equation}
Once supplemented with initial conditions on $\Cb_o^{-1}$,
Equation~\eqref{FRm} governs the evolution of the remodeled state from a material perspective\footnote{It is worth noting that starting from a function $\psi=\check\psi(\cdot,\Cb_o)$, one finds
\begin{equation}
\frac{\partial\check\psi}{\partial\Cb_o^{-1}} =-\Cb_o\frac{\partial\check\psi}{\partial\Cb_o}\Cb_o\quad\textrm{and}\quad
\Ho[(\Cb_o^{-1})^{\cdota}]=\Xb_o +\Cb_o\frac{\partial\check\psi}{\partial\Cb_o}\Cb_o\,.
\end{equation}
}, for a given external action $\Xb_o$ and energy function $\check\psi$. The  \textit{effective remodeling source}  is identified by the difference between the external source $\Xb_o$ and the \textit{Eshelby tensor} $\varrho_R\partial\check\psi/\partial\Cb_o^{-1}$.

\subsection{Pull-back and push-forward of mobility tensors}
\label{fht}
It is useful to highlight the connection between the material mobility tensor $\Ho$ and its spatial counterpart $\Go$ introduced above. The action of these fourth-order tensors on a material tensor $\Ub$ and a spatial tensor $\Vb$ can be represented in component form as
\begin{equation}\label{una}
\Ho[\Ub]=(\Ho_{ijhk}\eb^i\otimes\eb^j\otimes\eb^h\otimes\eb^k)( U^{mn}\eb_m\otimes\eb_n)=\Ho_{ijhk}U^{hk}\eb^i\otimes\eb^j\,,
\end{equation}
and
\begin{equation}\label{due}
\Go[\Vb]=(\Go_{ijhk}\gb^i\otimes\gb^j\otimes\gb^h\otimes\gb^k)(V^{mn}\gb_m\otimes\gb_n)=\Go_{ijhk} V^{hk}\gb^i\otimes\gb^j\,.
\end{equation}
Given the relations between material and spatial contravariant bases, we also have
\begin{equation}\label{tre}
\Go[\Vb]=\Go_{ijhk} V^{hk}\gb^i\otimes\gb^j=\Go_{ijhk} V^{hk}\Fb^{\rm -T}(\eb^i\otimes\eb^j)\Fb^{-1}\,.
\end{equation}
When $\Ub = \bar\Po[\Vb]$ is the contravariant pull-back of $\Vb$, so that $ U^{hk} =V^{hk}$, and for
\begin{equation}
    \Ho_{ijhk}=\Go_{ijhk}\,,
\end{equation}
we find
\begin{equation}\label{quattroP}
\Go[\Vb] =\Fb^{\rm -T}\Ho_{ijhk} U^{hk}(\eb^i\otimes\eb^j)\Fb^{-1} = \Po^{-1}\bigl[\Ho[\Ub]\bigr]\,,
\end{equation}
or equivalently,
\begin{equation}\label{quattro}
\Ho\bigl[\bar\Po[\Vb]\bigr] = \Po\bigl[\Go[\Vb]\bigr]\, , \qquad \text{for all } \Vb .
\end{equation}
Equations \eqref{quattroP}--\eqref{quattro} define the fourth-order tensor $\Ho$ as the covariant pull-back of $\Go$.

\section{Equivalence conditions}
Given the flow rules \eqref{FRs} and \eqref{FRm}, we seek to determine under which conditions they represent the material and spatial description of the same inelastic process, with the same stored elastic energy and dissipated power.

First, let us discuss the conditions about the stored elastic energy.
Given the specific free energy density $\psi_s(x,t)=\hat\psi(\Bb(x,t),\Bb_e(x,t))$, we now seek the form that the
specific free energy density $\psi(X,t) = \check\psi(\Cb(X,t),\Cb_o^{-1}(X,t))$ must take to satisfy
\begin{equation}\label{equiv}
\varrho \, \psi_s(x,t) \, \dd v =  \varrho_R \, \psi(X,t) \,\dd V \quad \textrm{with}\quad x=f(X,t)\quad\textrm{and}\quad\varrho\,\dd v =  \varrho_R\,\dd V \,.
\end{equation}
If \eqref{equiv} holds, then
\begin{equation}\label{equivtime}
\dot\psi_s(x,t) =  \dot\psi(X,t)\,,
\end{equation}
and, using \eqref{rates}$_1$, \eqref{psisD} and \eqref{psiD},
\begin{equation}
 \frac{\partial\check\psi}{\partial\Cb_o^{-1}} = \Fb^{\rm T}\frac{\partial\hat\psi_s}{\partial\Bb_e} \Fb\quad\textrm{or}\quad
 \frac{\partial\hat\psi_s}{\partial\Bb_e}  = \Fb^{\rm -T} \frac{\partial\check\psi}{\partial\Cb_o^{-1}} \Fb^{-1}\,,
\end{equation}
leading to
\begin{align}
 \frac{\partial\hat\psi_s}{\partial\Bb_e} \cdot \Bb_e^\triangledown
=  \left[\Fb^{\rm -T}\frac{\partial\check\psi}{\partial\Cb_o^{-1}} \Fb^{-1} \right] \cdot [\Fb(\Cb_o^{-1})^{\cdota} \,\Fb^{\rm T}]
= \frac{\partial\check\psi}{\partial\Cb_o^{-1}} \cdot (\Cb_o^{-1})^{\cdota}  \,.
\end{align}
Thus, (i) the part of the energy rate which goes into dissipation is the same and (ii) the material flow rule \eqref{FRm} can be written as
\begin{equation}\label{mflowr2}
   \Ho[(\Cb_o^{-1})^{\cdota}]=\Xb_o -\Fb^{\rm T}\frac{\partial\psi_s}{\partial\Bb_e}\Fb\,,
\end{equation}
or, using \eqref{smrelations1},
\begin{equation}\label{mflowr3}
   \Ho[(\Cb_o^{-1})^{\cdota}]=\Po\left[\Sigmab - \frac{\partial\psi_s}{\partial\Bb_e}\right]\,.
\end{equation}
Therefore, the equivalence of the spatial and material flow rules is guaranteed by the following condition
\begin{equation}\label{diseq}
\Ho[(\Cb_o^{-1})^{\cdota}] = \Po\bigl[\Go[\Bb_e^\triangledown]\bigr]\,,
\end{equation}
which holds if $\Ho$ is the covariant pull-back of $\Go$ (see \eqref{quattro}), that is, the two mobility tensors have the same covariant components in the spatial and material reference systems:
\begin{equation}\label{tempi}
    \Ho_{ijhk}=\Go_{ijhk}\,.
\end{equation}
In this case, the material flow rule \eqref{FRm} is simply the covariant pull-back of the spatial flow rule \eqref{FRs}.

\section{Concluding remarks}

In this contribution, we have revisited the formulation of flow rules for intrinsic metrics, with the specific aim of clarifying the relations between material (Lagrangian) and spatial (Eulerian) descriptions. By exploiting the covariant and contravariant pull-back operators of the inelastic strain measures $(\Cb_o, \Cb_o^{-1})$ and $(\Bb_e, \Bb_e^{-1})$, we have shown that the various metric rates are not independent, but are connected through some noteworthy relations. In the spatial formulation, the flow rule in terms of the upper-convected rate $\Bb_e^\triangledown$ naturally corresponds to a material formulation in the rate $(\Cb_o^{-1})^{\cdota}$, on which we focused our analysis. Upon choosing the spatial and material specific free energy functions and the dissipative parts of the remodeling forces appropriately, such that the covariant components of the mobility tensors are the same, we have shown that the material and spatial flow rules are simply related by a covariant pull-back. This provides a unifying viewpoint where material and spatial formulations of inelastic flow rules are just different representations of the same remodeling process. While material strain measures are more commonly adopted in solid mechanics \cite{Ciambella:2022c,Ciambella:2024} and spatial strain measures in nematic liquid crystals \cite{Turzi:2016,Turzi:2017,Turzi:2023}, the two can be reconciled by appropriate modeling choices.

The framework presented here could be well suited to describe macroscopic inelastic behaviors by choosing the most convenient representation of metric evolution.
Yet, the origin of these inelastic processes stems from changes occurring at the microstructural level, thereby necessitating a recognition of their inherent hierarchical structure, which demands a suitable mechanical and mathematical approach. In this respect, connections with microscopically-based  approaches grounded in Statistical Mechanics \cite{Giordano:2016,Giordano:2019,Binetti:2025} can be envisaged, with the aim of providing a multi-scale framework for remodeling in continuous media.

Future developments and collaborations could be focused on this hierarchical connection, as well as on applications of the present theory to specific prototype problems. For instance, it could be fruitfully employed to describe growth and morphogenesis \cite{Ackermann:2023,Carotenuto:2025,Riccobelli:2025}, remodeling in active materials and porous media \cite{Cavuoto:2025,Giammarini:2025}, dehydration \cite{Curatolo:2024}, and tissue viscoelasticity \cite{Dubik:2024} in a macroscopic perspective, possibly informed by microstructural information.

\bibliographystyle{plain}
\bibliography{Indam.bib}
\end{document}

%% file: packages.tex
\usepackage{comment}

\usepackage{lipsum}

\usepackage{xspace}
\usepackage{multirow}
\usepackage{booktabs}
\usepackage{graphicx}
\setkeys{Gin}{width=\linewidth,totalheight=\textheight,keepaspectratio}
\graphicspath{{graphics/}}
\usepackage{tikz}
\usetikzlibrary{decorations.pathmorphing}
\usetikzlibrary{patterns}
\usepackage{circuitikz}
\usepackage{xcolor}
\usepackage{pgfplots}

\usetikzlibrary{shapes.geometric}
\usetikzlibrary{calc,3d}
\usepackage{fancyvrb}
\fvset{fontsize=\normalsize}

\usepackage{enumitem}
\usepackage{framed}
\usepackage{quoting}
\usepackage{xcolor,colortbl}

 \colorlet{shadecolor}{cyan!15}

\usepackage{imakeidx}
\usepackage{amsmath}
\usepackage{amssymb}

\usepackage{mathrsfs}

\usepackage{enumitem}

\usepackage{mparhack}